\pdfoutput=1
\documentclass{aa}

\usepackage{graphicx}
\usepackage{txfonts}
\usepackage{amsmath}
\usepackage{xcolor}
\usepackage[colorlinks=true, linkcolor=blue, citecolor=blue, urlcolor=blue]{hyperref}
\usepackage{orcidlink}
\usepackage{placeins}

\newcommand{\rst}{\textit{Roman}}
\newcommand{\euclid}{\textit{Euclid}}

\begin{document}

\title{Galaxy-scale strong-lens candidates in \rst\ commissioning imaging\thanks{The full Table~D.1 is only available in electronic form at the CDS. F158 and colour images of all candidates are available at Zenodo \citep{zenodo_cutouts}.}}

\author{B.~C.~Nagam\inst{1}\orcidlink{0000-0002-3724-7694}
        \and
        P.~L.~Kelly\inst{1}\orcidlink{0000-0003-3142-997X}
       }

\institute{Minnesota Institute for Astrophysics, University of Minnesota,
           116 Church St SE, Minneapolis, MN 55455, USA\\
           \email{bnagam@umn.edu, plkelly@umn.edu}
          }

\date{Received XXX; accepted XXX}

\abstract
  {Galaxy-scale strong gravitational lenses measure the mass of galaxies
   and magnify distant sources, but they are rare. The \rst\ Space
   Telescope is expected to find more than $10^5$ of them, many in parts
   of the sky that \euclid\ will not observe.}
  {We search the first public \rst\ Wide Field Instrument imaging,
   taken during commissioning, for galaxy-scale strong-lens candidates,
   primarily in fields that the \euclid\ Wide Survey will not cover.}
  {We use F158 imaging of nine fields covering $6.4$\,deg$^2$. We
   train an ensemble of four convolutional neural networks on real
   galaxies from two fields, after removing the lens candidates we
   selected there by eye, with simulated lensed arcs added to real galaxies as lens examples.
   Without retraining, we rank about $920\,000$ galaxies in seven search
   fields ($5.6$\,deg$^2$) and inspect the top 1.5\%--4.0\% of each field
   by eye, grading them as secure (A), probable (B), or possible (C)
   lens candidates.}
  {We find 728 lens candidates: 34 of grade A, 254 of grade B, and 440 of
   grade C. Of these, 671, including 32 of grade A, have no lens reference in NED. In COSMOS the method was tested without training on this field. SIMBAD lists 55 known
   lenses and lens candidates in our COSMOS area. Only 20 of them show
   lensing features in our F158 images, because most were found in
   sharper \textit{HST} images. Our search, a network ranking followed by
   inspection by eye, finds 10 of these 20.  A second network, trained to
   find lensed quasars, finds one more, a compact galaxy lensed into four
   images. Of the 728 candidates, 362, including 23 of
   grade A, lie in the band around the ecliptic that the \euclid\ Wide
   Survey excludes. The lensed-quasar search, run on all nine fields
   ($6.4$\,deg$^2$), gives 19 candidates.
   We find between about 14 and 121 grade A and B candidates per square
   degree, lowest in the shallowest fields. In the
   search fields our grade A and B candidates amount to 14\%--41\% of the
   lenses forecast for \rst; the shortfall is mainly due to lenses with small Einstein radii and faint arcs that
   are hard to see by eye. One candidate, f99-A05, shows two arcs of
   different colour and is a possible double-source-plane lens.}
  {Even short commissioning exposures reveal dozens of new strong-lens
   candidates per square degree with \rst. A complete \rst\ lens-finding
   pipeline, trained on fields of different depth, will make full use of
   the coming surveys.}


\maketitle

\section{Introduction}
\label{sec:intro}

When a massive galaxy lies sufficiently close to the line of sight to a more distant
galaxy, its gravity can bend the light of the background source to form arcs,
multiple images, or a full Einstein ring. For galaxy-scale lenses these
features typically are found within about one to two arcseconds of the foreground galaxy.
Such systems are useful in several ways. They measure the total mass of the
lens galaxy inside the Einstein radius, and with it the amount and
distribution of dark matter \citep{treu2010strong, bolton2006sloan}. Small distortions
in the lensed images reveal low-mass dark matter clumps
\citep[e.g.,][]{vegetti2012gravitational}. The magnification lets us study faint, distant galaxies in more detail than would otherwise be possible. When the source
varies, as for a quasar or a supernova, the time delays between the images
measure the Hubble constant \citep{refsdal1964possibility, treu2016time}.

Strong lenses are rare, and only several thousand candidates are known
today \citep{SLED}, most of them from ground-based imaging. Space-based
surveys will change this. \euclid\ is expected to find about $170\,000$
galaxy-scale lenses over its wide survey \citep{collett2015population}, and its first
data already contain hundreds of new candidates
\citep{acevedo2025euclid, nagam2025euclid, walmsley2026euclid}. The \textit{Nancy Grace
Roman Space Telescope} \citep{Spergel2015, Akeson2019} will add to this. It
images $0.28$\,deg$^2$ at once with $0.11''$ pixels in the near-infrared,
where the old stellar populations of lens galaxies are bright and distant
sources are less affected by dust. Its High Latitude Wide Area Survey is
predicted to contain about $160\,000$ detectable lenses
\citep{wedig2025roman}, although earlier forecasts were up to ten times lower
\citep{weiner2020predictions, holloway2023detectability}.

The \euclid\ wide survey avoids the Galactic plane and the ecliptic
\citep{Scaramella2022}. Lenses in other parts of the sky can only be found
with other data. \rst\ began observing in 2026, and imaging taken
during its commissioning is already public. Many of these fields lie in
the band around the ecliptic that \euclid\ avoids, which makes them the
first place to look for strong lenses that \euclid\ will not see.

Inspecting every galaxy by eye is not practical, even in a few square
degrees. Convolutional neural networks (CNNs) are now the standard way to
select lens candidates \citep{Petrillo2017, Jacobs2019, Lanusse2018,
Metcalf2019}. Because few real lenses are known, these networks are mostly
trained on simulated lenses, and they often perform worse on real images
than on simulations. In the \euclid\ Early Release Observations, for
example, CNN candidate lists were only about 10\% pure, and visual
inspection was needed to build a reliable sample
\citep{acevedo2025euclid, nagam2025euclid}. The problem is greater for a new
telescope, where the noise, point spread function, and depth change from
field to field.

In this paper we search \rst\ commissioning imaging, mostly in fields
that the \euclid\ Wide Survey will not cover, for galaxy-scale strong-lens
candidates. We train CNNs on real
\rst\ cutouts from each field, add simulated lensed arcs to make the
positive examples, and inspect the highest-ranked sources by eye. The paper
is organised as follows. Section~\ref{sec:data} describes the data and the
fields. Section~\ref{sec:method} describes the training sets, the networks,
and the visual inspection. Section~\ref{sec:results} presents the candidates
and compares them with existing catalogues, and Sect.~\ref{sec:spectroscopy}
reports first spectroscopic observations of two grade A candidates. We discuss the results in
Sect.~\ref{sec:discussion} and conclude in Sect.~\ref{sec:conclusions}.

\section{Data}
\label{sec:data}

\subsection{\rst\ commissioning imaging}
\label{sec:data:commissioning}

We use imaging from the \rst\ Wide Field Instrument (WFI;
\citealt{schlieder2024survey}) taken during commissioning. The WFI has 18 detectors with $0.11''$ pixels and covers
$0.28$\,deg$^2$ in one pointing. Commissioning programmes observed many
fields for calibration to characterize, for example, the background or to test
the survey tiling. Many of the targeted fields lie at high Galactic latitude and
contain thousands of background galaxies, so they are also suitable for a
lens search.

We use the Level-3 (L3) data products from the Mikulski Archive for Space
Telescopes (MAST). An L3 product is a coadd of all exposures of one visit,
resampled onto a fixed sky cell with $0.055''$ pixels and calibrated to
surface brightness (MJy\,sr$^{-1}$). We use only the F158 filter
($\lambda \approx 1.6\,\mu$m). It is the filter with the most data in our
fields, and the only one observed in all of them. Where a sky cell
was observed in several visits, we combine the visit coadds into a
single stack with inverse-variance weights on the same sky-cell grid. All
downloads and stacks were made on the \rst\ Research Nexus.

\subsection{Fields}
\label{sec:data:fields}

We use commissioning fields with F158 imaging at high Galactic latitude ($|b| > 25^\circ$) that were available when we started this work. We excluded fields in the Galactic plane, in the Magellanic Clouds, and around bright clusters and nebulae, as well as
wavefront-sensing data taken out of focus. We also excluded the deep field of
programme 1084, which is far deeper than the other fields (up to about 15\,h of F158 imaging); our networks, trained at the depth of the
other fields, do not perform well on it. We will search it in future work, with networks trained on all commissioning fields, including fields of this depth.

Most of these fields lie where \euclid\ will not observe. The \euclid\
Wide Survey is drawn from a region of $17\,354$\,deg$^2$ defined by cuts
in ecliptic latitude ($|\beta| \geq 10^\circ$, against the zodiacal
light), Galactic latitude ($|b| \geq 23^\circ$, or $25^\circ$ at
$\delta \geq +30^\circ$), and extinction ($E(B-V) \leq 0.09$)
\citep[][their Figs.~15 and 17]{Scaramella2022}. Fields f16, f17, f21, and
f99, most of f20, and five of the six f23--28 pointings lie at
$|\beta| < 10^\circ$, outside this region; they contain 362 of our 728
candidates. Field f18 ($\beta = 11^\circ$), the southernmost f23--28
pointing ($\beta = -14^\circ$), and the edge of f20
($\beta \approx -10^\circ$) pass all three cuts and may be observed by
\euclid\ later; they contain 152 candidates. Field f14 ($\beta = 14^\circ$)
lies just above the extinction limit, with $E(B-V) \approx 0.10$
\citep{Schlafly2011}, and contains 31 candidates. COSMOS is a \euclid\
field (see below). We also checked every field against the public
\euclid\ archive: apart from COSMOS, no field has \euclid\ data from the
Quick Release Q1 \citep{EuclidQ1} or Data Release 1 \citep{EuclidDR1}
within $1^\circ$.

The fields are listed in Table~\ref{tab:fields}. Most come from programme
1020, which measured the sky background in several fields. Each of these
fields is a single WFI pointing, observed in one visit of four dithered exposures that together cover about $0.4$\,deg$^2$. Field f18 was observed twice. Fields f23 to f28
are six shallow pointings with only two exposures each, which we treat as
one field. Field f99 is a single deep pointing from programme 1083 with 48
exposures. The COSMOS field was observed by programmes 1049 and 1095 in up
to six short visits. Unlike the other fields, COSMOS has been observed by \euclid\
(it is an auxiliary field of DR1; \citealt{EuclidDR1}) and has been searched
for lenses many times. We include it because its known lenses show what our
search recovers. We did not use it for training, and we treat it as a
search field like the others.

We split the fields into two groups. Fields f16 and f17 are the
\emph{training fields}. We inspected them by eye and used them to build the
training set (Sect.~\ref{sec:method:training}). All other fields are
\emph{search fields}: the trained networks are applied to them without any
further training. The training fields cover $0.82$\,deg$^2$, and the search
fields cover $5.6$\,deg$^2$ in total.

\begin{table*}
\caption{\rst\ commissioning fields used in this work.}
\label{tab:fields}
\centering
\begin{tabular}{llrrrrrrrrr}
\hline\hline
Field & Prog. & RA & Dec & $b$ & $\beta$ & Area & $N_\mathrm{vis}$ &
$t_\mathrm{vis}$ & $N_\mathrm{gal}$ & $m_{50}$ \\
 & & (deg) & (deg) & (deg) & (deg) & (deg$^2$) & & (s) & & (mag) \\
\hline
\multicolumn{11}{c}{\it Training fields} \\
\hline
f16    & 1020       & 156.48 &   9.95 &  51.7 &   0.1 & 0.41 & 1 &   713 &  62\,766 & 23.0 \\
f17    & 1020       & 155.41 &  19.30 &  54.8 &   8.5 & 0.41 & 1 &   777 &  68\,975 & 23.1 \\
\hline
\multicolumn{11}{c}{\it Search fields} \\
\hline
f14    & 1020       & 229.47 &  -3.63 &  43.2 &  14.1 & 0.38 & 1 &   884 &  60\,064 & 23.1 \\
f18    & 1020       & 140.82 &  26.83 &  44.0 &  10.9 & 0.42 & 2 &   705 & 105\,719 & 23.6 \\
f20    & 1020       & 304.62 & -29.86 & -30.9 & -10.0 & 0.42 & 1 &   759 &  93\,728 & 23.3 \\
f21    & 1020       & 337.02 &  -8.49 & -51.3 &   1.0 & 0.41 & 1 &   747 &  89\,245 & 23.5 \\
f23--28 & 1020      & 320.42 & -20.31 & -41.8 &  -4.6 & 2.54 & 1 &   130 & 261\,195 & 22.4 \\
f99    & 1083       & 303.12 & -19.86 & -26.4 &   0.1 & 0.31 & 1 & 14\,113 & 118\,413 & 24.1 \\
COSMOS & 1049, 1095 & 150.40 &   2.29 &  42.4 &  -9.2 & 1.14 & 4 &   126 & 191\,365 & 22.8 \\
\hline
\end{tabular}
\tablefoot{RA and Dec are the median source positions; $b$ and $\beta$
are the Galactic and ecliptic latitudes. Area is the sky area covered by
detected sources. $N_\mathrm{vis}$ is the median number of F158 visits per
source and $t_\mathrm{vis}$ the median exposure time of one visit coadd.
$N_\mathrm{gal}$ is the number of extended sources with a cutout, after
removing stars and duplicates. $m_{50}$ is their median F158 magnitude in
a $1.3''$ radius aperture. Fields f23 to f28 are six separate pointings
with the same depth, which we search together; Table~\ref{tab:candidates}
(in full at the CDS) gives the pointing of each candidate.}
\end{table*}

\subsection{Source detection and cutouts}
\label{sec:data:cutouts}

We detect sources on the F158 stack of each sky cell with \textsc{SEP}
\citep{Barbary2016}, the Python version of \textsc{Source Extractor}
\citep{Bertin1996}. We first subtract a smooth background measured on a
$256 \times 256$ pixel grid. A source is any group of at least 40 connected
pixels above three times the background noise. We measure magnitudes in a
circular aperture of $1.3''$ radius and the half-light radius $r_{50}$ of
each source.

Point sources are not lenses, so we remove them. For each sky cell we
take the median $r_{50}$ of bright stars, and we remove every source with
$r_{50}$ below $1.25$ times this value. Neighbouring sky cells overlap, so
some sources are detected twice; we keep only one copy. We apply no
magnitude cut, so the sample goes as deep as each field allows.

For each remaining source we cut a $128 \times 128$ pixel stamp
($7.0'' \times 7.0''$) from the stack, centred on the source. This is large
enough to contain the arcs of a galaxy-scale lens, whose Einstein radius is
rarely larger than $2''$. The stamps keep the original surface-brightness
units, and the sky is not subtracted. Pixels outside the image or flagged
as bad are set to Not a Number (NaN). Sky positions come from the world coordinate system
of each coadd. We checked these positions against \textit{Gaia} DR3
\citep{GaiaDR3}. We matched unsaturated point sources with
$18 < m_\mathrm{F158} < 22$ to \textit{Gaia} stars within $0.5''$, after
moving the \textit{Gaia} positions to the epoch of our data with their
proper motions. In every field the median offset is at most 18\,mas in
each coordinate, and the scatter is 14--19\,mas, about a third of a
pixel. In total we
obtain about $1.05$ million galaxy cutouts, of which $131\,741$ are in the
training fields.

\section{Lens search}
\label{sec:method}

Our search has three steps. We first build a training set from the two
training fields, using visual inspection to remove real lens candidates from the
non-lens class (Sect.~\ref{sec:method:training}). We then train an ensemble
of CNNs on this set (Sect.~\ref{sec:method:classifier}). Finally, we rank
every galaxy in the search fields with the ensemble and inspect the
highest-ranked galaxies by eye (Sect.~\ref{sec:method:grading}).

\subsection{Training set}
\label{sec:method:training}

\paragraph{Non-lenses.}
Strong lenses are rare, so almost every galaxy in a field is a non-lens.
We therefore use all the galaxy cutouts of fields f16 and f17 as
non-lenses. This gives the network the full range of real galaxies, stars
that were not removed, blends, and image artefacts, all with the true noise
and point spread function (PSF) of \rst. To keep real lens candidates out of this
class, we first inspected the two fields by eye. We ranked the cutouts of
each field with a preliminary network, trained in the same way on that field
alone, and inspected the top $\sim$2500 of each ranking. All the galaxies we
selected (113 candidates of grades A, B, and C, plus 30 that we
later rejected) are removed from the non-lens class, together with any
source within $3''$ of an A, B, or C candidate, which removes parts of the
same system split by the detection. We also drop cutouts that contain NaN
pixels or strongly negative artefacts. This leaves $109\,455$ non-lenses.
After a final review of all candidates, the two training fields contain 8 grade A, 38 grade B, and 61 grade C candidates (Table~\ref{tab:summary}). Two of these grade B candidates, f16-B19 and f17-B20, were found later in the search for lensed quasars and were part of the non-lens class during training.

\paragraph{Lenses.}
Only a few real lenses are known in these fields, too few to train a
network. We therefore make the lens examples by adding simulated lensed
arcs to real galaxies. The arcs come from a bank of noiseless lensed
images rendered in advance. The lens mass is a singular isothermal
ellipsoid \citep{Kormann1994} with external shear up to 0.08 and small
perturbations from a Gaussian random field. The Einstein radius is drawn
log-uniformly between $0.4''$ and $3''$. The source is a S\'ersic profile
\citep{Sersic1963} with effective radius $0.05''$--$0.6''$, index
0.5--4, and axis ratio 0.3--0.95, plus up to four compact star-forming
clumps. We keep only systems with a total magnification of at least 3.
Each image is convolved with an F158 PSF from \textsc{STPSF}
\citep{Perrin2014} at a random detector position.

To make a lens example, we pick a random galaxy from the non-lenses as
the deflector. We choose an arc whose mass axis ratio is close to the axis
ratio of the galaxy light, rotate it to the position angle of the galaxy,
resample it to $0.055''$ pixels, and centre it on the galaxy. We scale the
arc to a signal-to-noise ratio (S/N) drawn log-uniformly between 30 and
1000, measured against the sky noise of the cutout, and add Poisson noise
for the arc light. The deflector light, its neighbours, and the background
noise are therefore all real. We made $10\,000$ lens examples in this way,
with a median Einstein radius of $1.1''$ and a median arc S/N of 180.

\paragraph{Splits.}
We split the galaxies into training (70\%), validation (15\%), and test
(15\%) sets by source. A galaxy used as a deflector is in the same set as
its clean version, and the test set uses arcs that the training set never
sees. The non-lens class is about eleven times larger than the lens class.
In each training epoch we use all the lens examples and an equal number of
non-lenses, drawn at random again each epoch, so that the network sees
balanced classes but many different non-lenses. The validation set is also
balanced.

\subsection{Classifier}
\label{sec:method:classifier}

The network input is a single $128 \times 128$ F158 cutout. We set the
floor of each cutout to the sky level minus three times the sky noise, the
ceiling to the brightest pixel, scale the cutout to the range 0--1, and
take the square root. This stretch shows faint arcs next to a bright
galaxy.

We use an ensemble of four DenseNet-121 networks \citep{Huang2017} from
the \textsc{timm} library \citep{Wightman2019}, initialised with ImageNet
weights and adapted to one input channel. Each member starts from a
different random seed and sees different non-lenses. We train with the
AdamW optimiser \citep{Loshchilov2019} (learning rate $3\times10^{-4}$,
weight decay $10^{-4}$, batch size 64) and a one-cycle learning-rate
schedule \citep{Smith2019} for up to 25 epochs. We stop when the
validation loss has not improved for six epochs and keep the best model.

During training we rotate the cutouts by multiples of $90^\circ$ and flip
them. We also add white Gaussian noise to each training cutout before the
stretch, with a standard deviation of $k$ times the sky noise and $k$ drawn
uniformly between 0 and 3. This hides the fine pixel texture of the two
training fields, so the network relies on the shapes of arcs and rings and
transfers better to fields with different depth and noise. Validation and
test cutouts are not changed. The lens score $p$ of a galaxy is the mean
output of the four members.

\subsection{Visual inspection and grading}
\label{sec:method:grading}

We apply the ensemble to every galaxy in the search fields and sort them by
$p$. The networks are not retrained for any search field. We then inspect
the highest-ranked galaxies by eye in pages of $5 \times 5$ cutouts, with a
choice of image stretch, and select those that show possible lensing
features. We stop when lens candidates become rare in the
ranking. The number of galaxies inspected in each field is given in
Table~\ref{tab:summary}.
All seven search fields were inspected with the ranking of the final
ensemble. The inspection and grading were carried out by the two
authors.

Each selected galaxy is then given one of three grades:
\begin{itemize}
  \item \textbf{Grade A}: secure candidates. The image shows clear lensing
        features, such as arcs, a ring, or multiple images arranged
        around the deflector.
  \item \textbf{Grade B}: probable candidates. Lensing features are present,
        but additional imaging or spectroscopy is needed to confirm them.
  \item \textbf{Grade C}: possible candidates. The features could be due to
        lensing, but could also come from the galaxy itself or its
        surroundings, such as spiral arms, tidal tails, ring galaxies, or
        mergers.
\end{itemize}
Galaxies that look lens-like at first but are clearly not lenses on a
closer look are rejected.

\section{Results}
\label{sec:results}

\subsection{Classifier performance}
\label{sec:results:performance}

On the test set of the training fields, which contains simulated lenses
and real non-lenses that the networks did not see during training, the
ensemble reaches an area under the receiver operating characteristic curve
(AUC) of $0.988$. At $p \geq 0.5$ it recovers 92\% of the simulated lenses
and flags 3.6\% of the non-lenses.

Simulated lenses are not a full test, because the networks may learn
features of the simulations rather than of real lenses. A better test is
how highly the real candidates rank in the search fields. Before the
final ensemble (the four networks of Sect.~\ref{sec:method:classifier},
trained on f16 and f17) was ready, we inspected field f18 with a
preliminary network trained on f18 itself and selected 78 candidates. These were
chosen independently of the final ensemble, so they give a test that is
not biased in its favour. Among all $105\,719$ galaxies of f18 they have
an AUC of $0.977$ under the final ensemble, and all five of their grade A
candidates rank within the top $0.4\%$. For the candidates of our final
search, the median grade A candidate is ranked in the top $0.06\%$ of its
field and every grade A candidate is in the top $2.2\%$. Grade B and C
candidates rank lower, with medians in the top $0.4\%$ and $0.6\%$.

The fraction of galaxies with $p \geq 0.5$ is between 4.5\% and 8.3\% in
most search fields (Table~\ref{tab:summary}), compared with 3.6\% of the
non-lenses in the test set. Field f99 is the exception, with 27\%. It was
observed with 48 exposures in one visit, much deeper than the training
fields, and the networks have not seen galaxies at this depth. A score
threshold therefore cannot be used in the same way in every field, and we
use the ranking within each field instead.

\subsection{Lens candidates}
\label{sec:results:candidates}

We inspected $29\,089$ galaxies by eye, between 1.5\% and 4.0\% of each
field (Table~\ref{tab:summary}). After merging 26 duplicate detections of 21 systems that the
detection split into two or more sources, we find 728 lens candidates: 34
of grade A, 254 of grade B, and 440 of grade C. Of these, 621 are in the
search fields (26 A, 216 B, and 379 C), and 107 are in the training fields, where
we found them while building the training set. Ten of the 728, eight of
them in the search fields, were found in the search for lensed quasars (Sect.~\ref{sec:disc:qso}).

\begin{figure*}
\centering
\includegraphics[width=17cm]{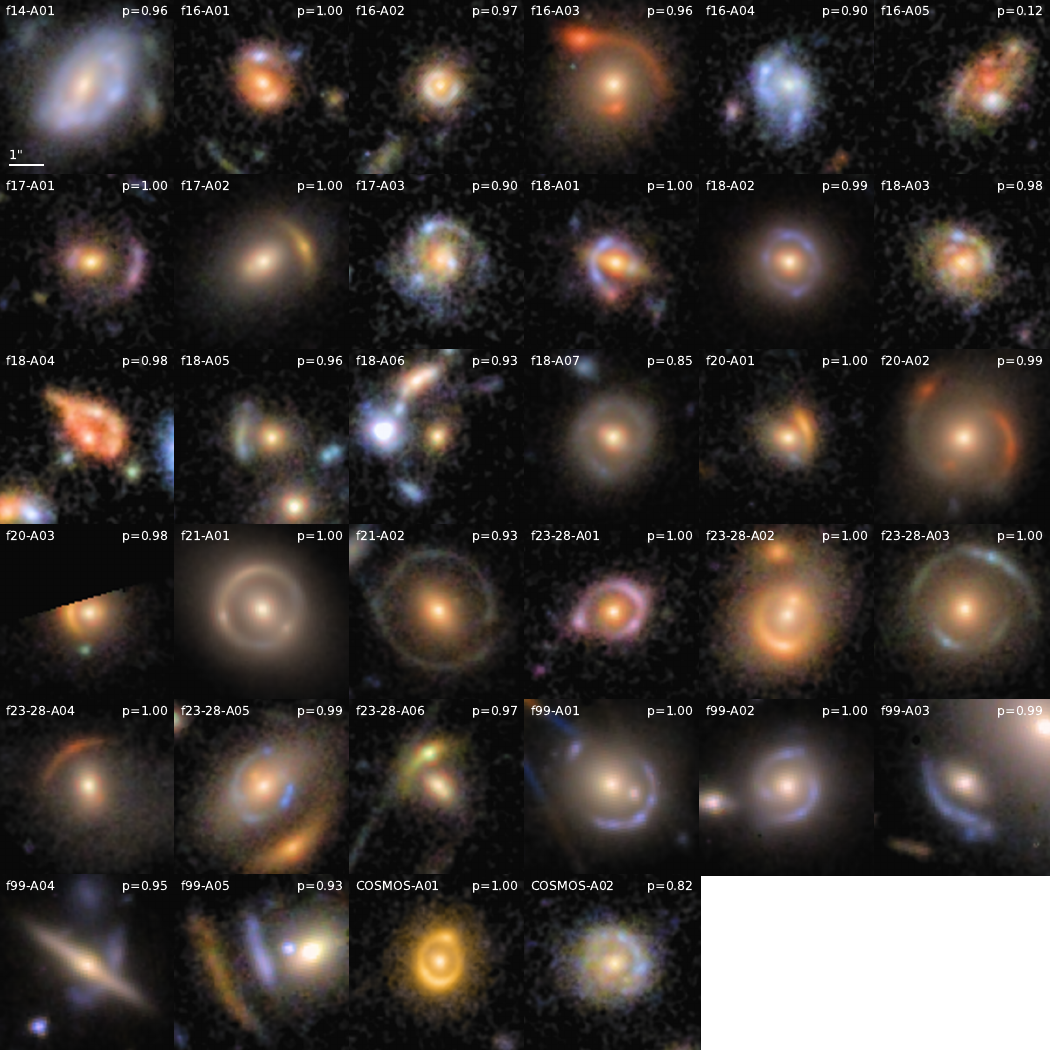}
\caption{Grade A lens candidates, shown as colour images processed for
display as described in Appendix~\ref{app:colour}. Each panel is
$5.2'' \times 5.2''$, with north up and east left. The label gives the
field and candidate name, and $p$ is the ensemble lens score. The F158
images used by the networks are shown in Fig.~\ref{fig:gradeA_pairs}.}
\label{fig:gradeA}
\end{figure*}

Figure~\ref{fig:gradeA} shows colour images of all grade A candidates.
Appendix~\ref{app:cutouts} shows all grade A candidates and examples of grades B and C
(Figs.~\ref{fig:gradeA_pairs}, \ref{fig:gradeB}, and \ref{fig:gradeC}), and images of all candidates are available at Zenodo \citep{zenodo_cutouts}. Each candidate is shown as
a pair of panels: the F158 stack used by the networks, at the native
$0.055''$ pixel scale, and the same colour image. All colour images of
candidates in this paper, of grades A, B, and C and of the lensed-quasar
candidates, are processed for display in the same way, as described in
Appendix~\ref{app:colour}. In the programme 1020 fields blue, green, and
red are F062+F087, F106+F129, and F158+F184+F213; in COSMOS and f99 we
use the two or three filters available. The colour
images are a visual aid only; the F158 panel shows the data as the
networks see them. For the visual grading we used simpler colour images made from all
available filters, and the colour is not used by the networks.
The positions, lens scores, and ranks of all candidates are listed in
Table~\ref{tab:candidates}, of which the grade A part is printed here and the full table is available at the CDS.

\begin{table*}
\caption{Lens search per field, compared with the forecast of \citet{wedig2025roman}.}
\label{tab:summary}
\centering
\setlength{\tabcolsep}{4.5pt}
\begin{tabular}{lrrrrrrrrrrrr}
\hline\hline
Field & Area & $t_\mathrm{exp}$ & $N_\mathrm{gal}$ & $f_{0.5}$ & $N_\mathrm{insp}$ &
A & B & C & Total & Lit. & $N_\mathrm{exp}$ & AB/$N_\mathrm{exp}$ \\
 & (deg$^2$) & (s) & & (\%) & & & & & & & & (\%) \\
\hline
\multicolumn{13}{c}{\it Training fields} \\
\hline
f16 & 0.41 & 713 & 62\,766 & -- & 2\,525 & 5 & 19 & 26 & 50 & 0 & 39--123 & 20--62 \\
f17 & 0.41 & 777 & 68\,975 & -- & 2\,575 & 3 & 19 & 35 & 57 & 0 & 39--123 & 18--56 \\
\hline
Total & 0.82 & & 131\,741 & & 5\,100 & 8 & 38 & 61 & 107 & 0 & 78--246 & 19--59 \\
\hline
\multicolumn{13}{c}{\it Search fields} \\
\hline
f14 & 0.38 & 884 & 60\,064 & 4.5 & 2\,200 & 1 & 11 & 19 & 31 & 0 & 36--114 & 11--33 \\
f18 & 0.42 & 1\,410 & 105\,719 & 7.0 & 1\,600 & 7 & 37 & 52 & 96 & 0 & 40--126 & 35--110 \\
f20 & 0.42 & 759 & 93\,728 & 8.3 & 2\,200 & 3 & 48 & 30 & 81 & 0 & 40--126 & 40--128 \\
f21 & 0.41 & 747 & 89\,245 & 5.4 & 3\,425 & 2 & 22 & 48 & 72 & 0 & 39--123 & 20--62 \\
f23--28 & 2.54 & 130 & 261\,195 & 5.9 & 4\,050 & 6 & 29 & 42 & 77 & 0 & 241 & 15 \\
f99 & 0.31 & 14\,113 & 118\,413 & 26.6 & 3\,750 & 5 & 31 & 45 & 81 & 0 & 93--713 & 5--39 \\
COSMOS & 1.14 & 504 & 191\,365 & 6.3 & 6\,764 & 2 & 38 & 143 & 183 & 57 & 108--342 & 12--37 \\
\hline
Total & 5.62 & & 919\,729 & & 23\,989 & 26 & 216 & 379 & 621 & 57 & 597--1785 & 14--41 \\
\hline
\end{tabular}
\tablefoot{$t_\mathrm{exp}$ is the median F158 exposure time per source,
summed over visits. $N_\mathrm{gal}$ is the number of galaxy cutouts and
$f_{0.5}$ the percentage with $p \geq 0.5$. $N_\mathrm{insp}$ is the
number of top-ranked cutouts inspected by eye. A, B, and C are the numbers
of unique candidate systems per grade, and Lit. is the number of these
that NED cites in a lens search (Sect.~\ref{sec:results:crossmatch}).
$N_\mathrm{exp}$ is the number of detectable lenses expected from
\citet{wedig2025roman} for the field area, using 95--300\,deg$^{-2}$ for the
single-visit fields and COSMOS, 95\,deg$^{-2}$ for f23--28, and
300--2300\,deg$^{-2}$ for f99 (Sect.~\ref{sec:disc:yield}). The last column
is the number of grade A and B candidates as a percentage of
$N_\mathrm{exp}$. The training fields were inspected with preliminary
single-field networks, and all search fields with the final ensemble.}
\end{table*}

\subsection{Cross-match with existing catalogues}
\label{sec:results:crossmatch}

We matched all candidates to the NASA/IPAC Extragalactic Database (NED)
within $3''$ and searched the literature for lens catalogues that list
them. None of the candidates outside COSMOS lies in an area covered by
\euclid\ data so far: we searched the public \euclid\ archive (Q1 and DR1)
around every field (Sect.~\ref{sec:data:fields}).

COSMOS has been searched for lenses in \textit{HST}, ground-based, and
\textit{JWST} imaging \citep[e.g.][]{Faure2008, Nightingale2025}. Of our
183 COSMOS candidates, 57 match a galaxy that NED lists as a lens or cites in a
paper on lens searches, namely both grade A candidates, 16 of the 38 grade B, and
39 of the 143 grade C. No candidate outside COSMOS has such a match. A citation in NED does not mean that the galaxy was reported as a lens, and only 10 of the 57 are lens systems listed in SIMBAD (see below).
COSMOS was not used for training. Its total F158 exposure
of about 500\,s is similar to that of the training fields, but it is
split into four short visits from two other programmes, so the noise and
the galaxies are different from those the networks were trained on. The
lens systems listed in SIMBAD for COSMOS are therefore an independent test of the ranking.

We do not recover every known candidate lens in COSMOS. SIMBAD \citep{Wenger2000}
lists 55 lens systems and candidate lens systems inside our COSMOS footprint: 44 \textit{HST}/ACS
candidates of \citet{Faure2008, Faure2011}, six SL2S systems of
\citet{More2012}, the quadruple lens of \citet{vanderWel2013}, and four
systems from other studies. Ten of these 55 are among the candidates of
the main search. An eleventh, the quadruple lens J1000+0221 of
\citet{vanderWel2013} (COSMOS-B39), was ranked far below the inspected
depth and was found only in the search for lensed quasars
(Sect.~\ref{sec:disc:qso}). We therefore recover 11 of the 55; one of them, COSMOS-C74, has no lens reference in NED and is not among our 57 cited candidates. The other
47 of the 57 are not in this SIMBAD list. NED cites
them in papers on lens searches, but we have not checked whether they are
among the candidates of those searches, so many of them may not have been reported as lenses before. The 45
SIMBAD systems that the main search misses, including J1000+0221, are shown in Appendix~\ref{app:missed}, next
to their \textit{HST}/ACS F814W images. In COSMOS we inspected by eye the
6\,764 highest-ranked galaxies, the top 3.5\% of the ranking
(Sect.~\ref{sec:method:grading}). Seven of the 45 were ranked within
these 6\,764 but were not selected by eye, and for two more a neighbouring
source within $3''$ was ranked within them. The other 36 were ranked
lower, so we never inspected them. One of the 45, SL2S J095921+020638, is the same system as COSMOS 5921+0638 (COSMOS-C91), which we recover.

Most of the missed systems were found in imaging that are deeper and at shorter wavelengths with a smaller PSF
than the Roman commissioning data. In $0.2''$ radius apertures on blank sky we measure a median
$5\sigma$ limit of 26.9\,mag (AB) in the \textit{HST} F814W images of
Appendix~\ref{app:missed} and 26.3\,mag in our COSMOS F158 data, and the
point spread function has a full width at half maximum of about $0.1''$
in F814W against $0.18''$ in our F158 coadds, measured on stars. At the
same wavelength, the wide \textit{HST} F160W imaging of COSMOS reaches a
$5\sigma$ point-source limit of about 25.1\,mag \citep{Mowla2019}, so our
F158 data are not shallower than \textit{HST} in the near-infrared. The
difference from F814W is mainly in wavelength and resolution: lensed
sources are often blue, star-forming galaxies whose arcs are brighter
relative to the red deflector in F814W than in F158. Comparing the two images by eye, 27 of the 45 show no lensing
feature in either image, and 8 show an arc only in F814W. Four have arcs
or rings that are clear in F158: COSMOS 5940+3253 and 5931+0229, which
were inspected but not selected, and COSMOS 5929+1352 and 0050+4901,
which were ranked below the inspected depth. Six more show a possible
feature in F158. Of the 20 SIMBAD systems with a clear or possible
lensing feature in F158, we therefore recover 10, and of the 14 with a
clear feature, 10. Which systems show a feature in F158 is a visual
judgement, so these recovery fractions (10 of 20 and 10 of 14) are
uncertain.

Outside COSMOS, none of our candidates has a lens reference in NED. In total, 671 of the 728 candidates (32 of grade A, 238 of grade B, and 401 of grade C) have no lens reference in NED, and only 11 (one of grade A, four of grade B, and six of grade C) are lens systems already listed in SIMBAD. Of the 671, COSMOS-C74 is one of these SIMBAD systems, so between 670 and 717 of our candidates are new.

NED gives a redshift for 179 candidates, 172 of them in COSMOS. Of these, 113 are spectroscopic, 60 are photometric, and 6 are of unknown type. They are measured at the position of the central galaxy, so they most likely trace the deflector. Three grade A candidates have a spectroscopic redshift in
NED, COSMOS-A01 ($z = 0.738$), COSMOS-A02 ($z = 0.687$), and f21-A01
($z = 0.354$). No source redshifts are known for the new candidates.
\section{MMT spectroscopy of f18-A01 and f18-A02}
\label{sec:spectroscopy}

We observed the grade A candidates f18-A01 and f18-A02 with the integral field unit
(IFU) of the Binospec spectrograph \citep{fabricant2019binospec} on the
6.5\,m MMT on 2026 December 11 and 17 UT, respectively. The IFU footprint covers approximately
$16''\times12''$ with 0.6$''$ hexagonal lenslets. We acquired three
exposures of 600\,s with the 270 lines\,mm$^{-1}$ grating, which covers
3800--9200\,\AA, at airmass 1.03--1.06 and in seeing of about $0.7''$.
The data were reduced with PypeIt \citep{prochaska2020pypeit} into a
data cube, which is not flux calibrated. The deflector for f18-A02 is detected in the continuum, but the spectrum is too noisy to show absorption features, so we cannot measure its redshift.

\section{Discussion}
\label{sec:discussion}

\subsection{Lens yield compared with \rst\ forecasts}
\label{sec:disc:yield}

\citet{wedig2025roman} simulated the lens population that \rst\ can be expected to detect. For
a single 146\,s exposure, as planned for the High Latitude Wide Area
Survey, they predict about 95 detectable galaxy-scale lenses per square
degree, or about $160\,000$ in the $1700$\,deg$^2$ survey. For four
coadded exposures the upper limit rises to about 300 per square degree,
and for the much deeper exposures of the High Latitude Time Domain Survey
($12\,500$\,s) to about 2300 per square degree. Earlier forecasts are lower:
about 8 per square degree \citep{weiner2020predictions} and about 52 per square
degree \citep{holloway2023detectability}. The differences come mainly from the assumed lens and source populations and from the definition of a detectable lens.

We compare these forecasts with our fields in Table~\ref{tab:summary}.
For each field we take the density for the exposure time that is closest
to that of our data; their simulations use F129 and do not cover our
exact exposure times. The 1020 fields and COSMOS have between 500\,s and
1400\,s of F158 exposure, close to the four-exposure case (584\,s), so we
use 95--300 per square degree. Fields f23--28, with about 130\,s,
correspond to a single exposure, and f99, with $14\,000$\,s, to the
time-domain survey; we use 300--2300 per square degree. Over the seven search fields, the forecast gives about 600 to
1800 detectable lenses. We find 242 grade A and B candidates, which is 14\% to 41\% of the
forecast (242 of 1785 and of 597). Including grade C, we find 621
candidates, or 35\% to 104\% of the forecast.

The forecast is for \rst, but for simulated F129 images with exposure times and noise that differ from those of our commissioning data, so this is not a direct comparison. With that caveat, our numbers of candidates are below the forecast in most fields. Only in f18 and f20 do our grade A and B candidates reach the lower end of the forecast. Several effects may contribute to this difference. First, the forecast counts a lens as detectable if its images reach a S/N of 20 and are separated by at least $0.3''$. Many such lenses have small Einstein
radii and faint arcs that lie inside the light of the deflector; they are
hard to see by eye in a single filter and would not be graded A or B.
Our training set also contains only Einstein radii above $0.4''$. In each field we inspected by eye only the galaxies with the highest
network scores, in pages of $5 \times 5$ cutouts, and stopped when lens
candidates became rare. Because the fields differ in depth and in their
number of galaxies, this happened at different points, between the top
1.5\% and 4.0\% of each field. Lenses that the network scored lower
were never inspected. Third, the forecast measures detectability in F129, while we search in
F158 alone. We therefore miss some real lenses, while some of our grade B and C
candidates will not be lenses, so our counts are not a direct measure of
the number of lenses. They are closer to the
forecast of \citet{holloway2023detectability}, which gives about 290 lenses in our
search area, and already well above the 8 per square degree of
\citet{weiner2020predictions}.

The yield per square degree differs strongly between fields, depending in part on their depth. The shallow fields f23--28
give about 14 grade A and B candidates per square degree, the single-visit
1020 fields and COSMOS between 32 and 121, field f18 with two visits about
105, and the deep field f99 about 116. The shallowest fields give the
fewest candidates, as expected from the forecasts, but fields of the same
depth differ by a factor of four. Most of this scatter is in grade B, which
depends on how strict the grading is and how far down the ranking we
inspected, and the small areas add Poisson noise. The candidates are not
spread evenly even within f23--28: the two southernmost pointings, f27
and f28, hold 24 of its 35 grade A and B candidates, although all six pointings have the same depth and similar numbers of galaxies
(39\,000--49\,000 each). We have not investigated whether this may plausibly reflect
cosmic variance or instead may have a different explanation. For f99 the forecast is
uncertain, because at its depth of about $14\,000$\,s in F158
\citet{wedig2025roman} compute only an upper limit (2300 per square
degree for $12\,500$\,s), and our search there is less efficient: the networks were trained on single-visit data and give
$p \geq 0.5$ to more than a quarter of its galaxies
(Sect.~\ref{sec:results:performance}). A complete inspection of a few fields, and
simulated lenses injected into every field, are needed to measure 
completeness and turn these counts into a lens density that can be
compared directly with the forecasts.

\subsection{Transfer between fields}
\label{sec:disc:transfer}

The networks were trained on two single-visit fields and applied to fields
with different depth, PSF, and noise without retraining. In fields with a
similar depth the ranking works well: grade A candidates are found near the
top of the ranking, and in COSMOS, which the networks never saw, we
recover 10 of the 20 known systems whose lensing features are visible in
F158. In the much deeper field f99, more than
a quarter of all galaxies receive $p \geq 0.5$. The ranking is still useful
there, but the absolute score is not. In earlier tests, not shown here,
networks trained on a single field transferred poorly to fields of
different depth; adding noise during training reduced this problem but
did not remove it. For the full
\rst\ surveys, which will combine images of very different depth, the
training set should therefore include data from several fields and
depths, together with the candidates found in this work once they are
confirmed.

\subsection{A possible double-source-plane lens: f99-A05}
\label{sec:disc:dspl}

One candidate may deserve special attention. f99-A05
(J201122.28$-$194118.9, $p = 0.93$) shows two lensed arcs around the same
deflector, and the two arcs have clearly different colours. A natural
explanation is that the arcs are images of two different background
galaxies at different redshifts, lensed by the same foreground galaxy.
Such double-source-plane galaxy-scale lenses are rare
\citep{Gavazzi2008}. They are valuable because the ratio of the two
Einstein radii depends on the distances to the two sources, which makes
them a probe of cosmology that is independent of the Hubble constant
\citep{CollettAuger2014}. They also constrain the mass of the first source,
which acts as a second lens.

\begin{figure}
\centering
\includegraphics[width=\hsize]{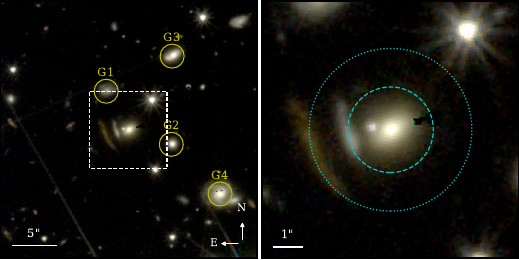}
\caption{Surroundings of f99-A05 in a colour image (F106, F146, F158),
with an asinh stretch per filter and no further processing.
Left: $30''$ field; G1--G4 are the brightest galaxies within $15''$ of the
deflector, with $\mathrm{F158} = 22.7$, 21.5, 20.7, and 19.9 and
$\mathrm{F106}-\mathrm{F158} = 0.35$, 0.49, 0.61, and 0.62 (deflector:
20.7 and 0.70). The dashed box marks the right panel. Right: $9''$ zoom
with circles of radius $1.5''$ and $2.85''$ about the deflector, the
distances of the two arcs. North is up and east is left.}
\label{fig:f99A05env}
\end{figure}

After subtracting a model of the deflector light (two concentric
S\'ersic components) from images matched to the same point spread
function, the inner arc lies about $1.5''$ from the deflector and has
$\mathrm{F106}-\mathrm{F158} \approx 0.3$, and the outer arc lies about
$2.85''$ from it and has $\mathrm{F106}-\mathrm{F158} \approx 1.35$. These
values change by less than 0.1\,mag with the choice of arc pixels.
The colours of f99 come from only three filters, F106, F146, and F158,
observed in a single visit each. The difference in colour could therefore also come
from two parts of one source with different stellar populations, such as
a star-forming clump and an older bulge, or from an unrelated galaxy close
to the line of sight. A fit of the templates of \citet{Coleman1980}, as
extended by \citet{Bolzonella2000}, to the three-band photometry gives
rough redshifts (ranges with $\Delta\chi^2 < 4$). The deflector, fitted
with early-type templates, has $z \approx 1.0$ (0.6 to 1.3). The outer arc
is much redder in $\mathrm{F106}-\mathrm{F146}$ ($1.00 \pm 0.09$) than in
$\mathrm{F146}-\mathrm{F158}$ ($0.34 \pm 0.08$), as expected for a
$4000$\,\AA\ break between F106 and F146, and fits $1.4 \lesssim z
\lesssim 3.4$, with a best fit at $z \approx 2.3$. The inner arc shows no
break, with both colours near 0.1, and fits $z \lesssim 0.7$,
$1.0 \lesssim z \lesssim 1.45$, or $z \gtrsim 3.9$; behind the deflector,
only the last two are possible. The two arcs can lie at the same redshift
only near $z \approx 1.4$, at the edge of the range allowed for each, so
the photometry favours two sources but cannot rule out one. Template fits
to three bands are uncertain; imaging in more filters would narrow the
photometric redshifts, and spectroscopy of both arcs would settle the
question. A lens model that fits both arcs with one deflector would be a further test. Both arcs are oriented roughly
tangentially to the deflector and bend around it, but they are flatter
than circles centred on it, and the inner arc, which is almost straight,
could also be an edge-on disc (Fig.~\ref{fig:f99A05env}). No galaxy close
enough to act as a second deflector is visible: the nearest galaxies,
about $5''$ away, are 0.8 to 2\,mag fainter. Two galaxies $10''$ and
$13''$ to the west have the same $\mathrm{F106}-\mathrm{F158}$ colour as
the deflector, so it may belong to a group that adds to the lensing mass.

\subsection{Other notable candidates}
\label{sec:disc:notable}

Two more grade A candidates have colours that may make them worthy of follow-up imaging or spectroscopy. We subtracted the deflector light as for f99-A05 and measured the
brightest features in $0.17''$ radius apertures, with two estimates of
the local background; the ranges below cover both estimates.

In f23-28-A03 the two brightest images lie on opposite sides of the
deflector, $1.1''$ and $1.7''$ from its centre. In both, the F106 flux
is 1.9 to 2.2 times the F129 flux and the F158 flux is 1.6 to 1.8 times
the F184 flux. Fainter parts of the same ring, and the images of
f20-A02 and f16-A03 measured in the same way, have ratios below
1.1, so the excess is unlikely to come from the calibration of one
filter. Emission lines can produce such a pattern: [\ion{O}{iii}] in F106
and H$\alpha$ in F158 would place the source at $z \approx 1.1$--1.4.
Only a spectrum can confirm a contribution from emission lines.

In f20-A02 the three brightest images have similar, red colours
($\mathrm{F087}-\mathrm{F158} \approx 2.2$--3.1), while fainter
features east and south of the deflector, detected at only 5 to
$8\sigma$ in F062, are bluer ($\mathrm{F087}-\mathrm{F158} \approx -0.3$
to 1.0). These could be a second source, but they could equally be blue parts of the same galaxy, and
their colours depend on how the deflector light is subtracted. Neither
system is confirmed without a lens model and redshifts.

\subsection{Candidate strongly lensed quasars}
\label{sec:disc:qso}

A strongly lensed quasar looks different from the extended arcs in
our training set: it shows two or four compact images of the same colour
around the deflector. To look for such systems we trained a second
ensemble with the same networks and training recipe
(Sect.~\ref{sec:method:classifier}), in which the lensed source is a point
source. We placed $10\,000$ simulated quadruple images, from a singular
isothermal ellipsoid with external shear and an empirical point spread
function built from 321 isolated stars, around real f16 and f17
galaxies brighter than $\mathrm{F158} = 22.5$. The Einstein radii,
$0.4''$ to $2.5''$, scale with the deflector luminosity, and the
total signal-to-noise ratio of the images is 100 to 1000. We did not
simulate doubles, although they are several times more common than
quadruple lenses. In a single filter at our resolution, two point
sources on either side of a galaxy are easily mimicked by a galaxy with a
star or compact companion nearby, so a search for doubles would need
colour information to keep the number of false positives manageable. All
$131\,474$ other f16 and f17 cutouts, and $10\,000$ galaxies with one to
four randomly placed point sources added, were the non-lenses. In each
of the nine fields we inspected the 200 highest-ranked cutouts fainter
than $\mathrm{F158} = 18$ (brighter ones are mostly saturated stars),
$1\,800$ in total, selected 91, and graded them on colour images made as
in Fig.~\ref{fig:gradeA}.

We grade 19 of them as possible lensed quasars (Table~\ref{tab:qso_sn}):
4 of grade A, 8 of grade B, and 7 of grade C. The grade A candidates are
shown in Fig.~\ref{fig:qso_sn}, and those of grades B and C in
Fig.~\ref{fig:qso_BC} of Appendix~\ref{app:cutouts}. Four of the 19 were first graded as galaxy-scale lens
candidates. In f16-Q01 and f23-28-Q01, four
compact red images of similar colour lie around a fainter centre, about
$1''$ across, and f23-28-Q02 shows two compact sources $0.5''$ apart.
COSMOS-Q03 shows two compact sources in a blue galaxy; both are also
visible in the \textit{HST}/ACS F814W image from 2005, so they are not a
recent transient. None of the 19 is listed as a quasar or a lens in NED.
Galaxies in f16 and f17 were non-lenses in this training set, so
candidates there (marked $\dagger$) were selected against it.

The same inspection gave ten galaxy-scale lens candidates that the main
search missed, eight of grade B and two of grade C, which we add to the
catalogue of Sect.~\ref{sec:results:candidates}. One of them, COSMOS-B39,
is the quadruple lens J1000+0221 of \citet{vanderWel2013}, which the main
ensemble ranked $35\,775$th. Spectra are needed to confirm any of these
systems: the images of a lensed quasar share one spectrum.

\begin{figure}
\centering
\includegraphics[width=\hsize]{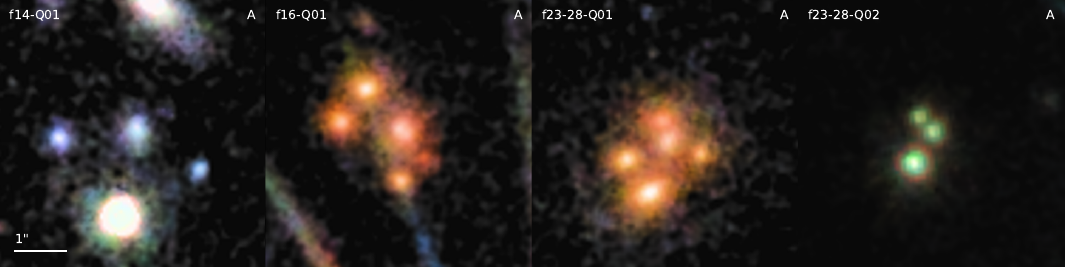}
\caption{Colour images of the grade A lensed-quasar candidates of
Table~\ref{tab:qso_sn}, made as in
Fig.~\ref{fig:gradeA}, $5.2''$ on a side. The bar is $1''$. Grades B
and C are shown in Fig.~\ref{fig:qso_BC}.}
\label{fig:qso_sn}
\end{figure}

\begin{table*}
\caption{Lensed-quasar candidates.}
\label{tab:qso_sn}
\centering
\small
\begin{tabular}{llcrrc}
\hline\hline
ID & Name & Grade & RA & Dec & F158 \\
\hline
f14-Q01 & J151734.00-034137.4 & A & 229.39165 & $-3.69371$ & 22.8 \\
f16-Q01$^\dagger$ & J102712.16+094538.3 & A & 156.80069 & $+9.76065$ & 21.3 \\
f23-28-Q01 & J213248.20-293450.1 & A & 323.20082 & $-29.58057$ & 20.8 \\
f23-28-Q02 & J211213.82-114733.9 & A & 318.05756 & $-11.79275$ & 18.8 \\
f16-Q02$^\dagger$ & J102609.90+095021.2 & B & 156.54124 & $+9.83924$ & 22.6 \\
f18-Q01 & J092307.09+271630.0 & B & 140.77953 & $+27.27501$ & 20.9 \\
f18-Q02 & J092156.93+265949.3 & B & 140.48721 & $+26.99703$ & 22.2 \\
f23-28-Q03 & J213340.12-292503.9 & B & 323.41718 & $-29.41774$ & 19.5 \\
f99-Q01 & J201100.44-200053.4 & B & 302.75182 & $-20.01483$ & 23.4 \\
COSMOS-Q01 & J100137.21+022804.7 & B & 150.40504 & $+2.46798$ & 21.0 \\
COSMOS-Q02 & J100053.38+015240.8 & B & 150.22240 & $+1.87799$ & 20.3 \\
COSMOS-Q03 & J100218.99+020759.1 & B & 150.57911 & $+2.13308$ & 21.2 \\
f14-Q02 & J151849.76-035040.4 & C & 229.70733 & $-3.84457$ & 18.9 \\
f14-Q03 & J151722.06-034039.7 & C & 229.34192 & $-3.67770$ & 21.5 \\
f17-Q01$^\dagger$ & J102056.27+192330.5 & C & 155.23444 & $+19.39181$ & 21.9 \\
f18-Q03 & J092322.76+263719.5 & C & 140.84483 & $+26.62208$ & 22.6 \\
f21-Q01 & J222712.89-082650.2 & C & 336.80371 & $-8.44728$ & 22.6 \\
f21-Q02 & J222704.63-083517.4 & C & 336.76931 & $-8.58816$ & 22.8 \\
f21-Q03 & J222818.53-081824.9 & C & 337.07722 & $-8.30691$ & 22.3 \\
\hline
\end{tabular}
\tablefoot{RA and Dec in degrees (J2000), F158 in AB magnitudes.
$^\dagger$~Training field of the point-source ensemble, whose galaxies
were used there as non-lenses; these candidates were found despite this.}
\end{table*}

\subsection{Limitations}
\label{sec:disc:limits}

Our sample has several limitations. The grades come from visual
inspection, which is subjective. Grade C in particular will contain many
non-lenses, such as spiral and ring galaxies and mergers. We inspected
only the top few per cent of each ranking, so lenses with low scores are
missed. The main networks were trained only on galaxy--galaxy lenses with
simulated arcs and may miss lenses that look different, for example
lenses with faint deflectors or group-scale lenses. The second ensemble searches for lensed quasars (Sect.~\ref{sec:disc:qso}), but it was trained only on quadruple images, so doubly imaged quasars are largely missed.
Finally, with one or two visits per field, many arcs are close to the
noise level. Deeper \rst\ data of the same fields and spectroscopic
follow-up will be needed to confirm the candidates.
\section{Conclusions}
\label{sec:conclusions}

We searched \rst\ WFI commissioning imaging for galaxy-scale strong-lens
candidates, and have restricted our effort primarily to fields that the
\euclid\ Wide Survey will not cover. We trained an ensemble of four CNNs
on real F158 cutouts from two fields, f16 and f17, with simulated arcs
added to real galaxies as lens examples and the visually selected lens
candidates removed from the non-lenses. Without retraining, we applied
the ensemble to about $920\,000$ galaxies in seven search fields covering
$5.6$\,deg$^2$. Our main results are:
\begin{enumerate}
  \item By inspecting the top-ranked galaxies of each field by eye, we
        find 728 lens candidates: 34 grade A, 254 grade B, and 440 grade C.
        Of these, 671, including 32 grade A candidates, have no lens reference in NED, and only 11 are lens systems already listed in SIMBAD.
  \item The ensemble ranks real candidates highly. The median grade A candidate is in the top 0.06\% of its field. In COSMOS, which was
        not used for training, SIMBAD lists 55 known lens systems and
        candidates. We recover 11 of them, including 10 of the 20 whose
        lensing features are visible in F158. The 45 that the main search
        misses are shown in Appendix~\ref{app:missed}; most of them were
        found in deeper, higher-resolution \textit{HST} imaging.
  \item Our grade A and B candidates amount to 14\% to 41\% of the
        lenses forecast for these fields by \citet{wedig2025roman}. We believe the gap is mostly due to lenses
        with small Einstein radii not included in our training set and faint arcs, and to the limited extent
        of our visual inspection of candidates. The shallowest fields, f23--28, give
        the fewest grade A and B candidates, about 14 per square degree.
        The other search fields give between 32 (f14) and 121 (f20) per
        square degree.
  \item f99-A05 shows two arcs of different colour around one deflector
        and is a candidate double-source-plane lens.
  \item A second ensemble, trained on simulated quadruply imaged quasars, gives 19 lensed-quasar candidates (4 of grade A) and and
        recovers the known quadruple
        lens J1000+0221.
    \item MMT/Binospec IFU observations of f18-A01 and f18-A02 detect the deflector continuum but are too noisy to give a redshift.
\end{enumerate}

These are among the first strong-lens candidates found with \rst.
About half of them, including 23 of the 34 grade A candidates, lie in the
band around the ecliptic that the \euclid\ Wide Survey will not observe. Our next step
is to improve the lens-finding pipeline for \rst. We will train the
networks on data of several depths, so that the scores transfer to deep
fields such as f99, and include lenses with smaller Einstein radii. We
will use all available filters, not only F158, both to rank the galaxies
and to search for doubly imaged quasars. Better-calibrated scores will
let us inspect further down each ranking with less visual grading. The
pipeline will then classify the lensed source and estimate the lens
parameters. We plan to run it on new \rst\ data as they become
public, and to use the candidates found here, together with their
follow-up, to train and test it.

\begin{acknowledgements}
This work was supported by the \rst\ Space Telescope Cycle~1 General Investigator program through NASA proposal ID 10267 (program ID 19074).
This work is based on observations made with the NASA Nancy Grace Roman
Space Telescope. The data were obtained from the Mikulski Archive for
Space Telescopes at the Space Telescope Science Institute, which is
operated by the Association of Universities for Research in Astronomy,
Inc., under NASA contract NAS5-26555 for Roman. These observations are
associated with the commissioning programmes 1020, 1049, 1083, and 1095.
This work made use of services provided by the Roman Research Nexus, a cloud-based science platform developed, maintained and supported by the Space Telescope Science Institute, which is operated by the Association of Universities for Research in Astronomy, Inc., under NASA contract 80GSFC190054 for Roman.
This research is based on observations made with the NASA/ESA
\textit{Hubble} Space Telescope obtained from the Space Telescope Science
Institute, which is operated by the Association of Universities for
Research in Astronomy, Inc., under NASA contract NAS5--26555. These
observations are associated with programmes 9822 and 10092 and with further programmes combined in the Hubble Advanced Products mosaics, including 12328, 12461, 13641, 15697, 16684, 17091, and 17130.
This work has made use of data from the European Space Agency (ESA)
mission \textit{Gaia} (\url{https://www.cosmos.esa.int/gaia}), processed
by the \textit{Gaia} Data Processing and Analysis Consortium (DPAC,
\url{https://www.cosmos.esa.int/web/gaia/dpac/consortium}). Funding for
the DPAC has been provided by national institutions, in particular the
institutions participating in the \textit{Gaia} Multilateral Agreement.
This research has made use of the SIMBAD database, operated at CDS, Strasbourg, France.
This research has made use of the NASA/IPAC Extragalactic Database (NED),
which is funded by the National Aeronautics and Space Administration and
operated by the California Institute of Technology.
Observations reported here were obtained at the MMT Observatory, a joint facility of the University of Arizona and the Smithsonian Institution.
\end{acknowledgements}

\bibliographystyle{aa}
\bibliography{references}

\begin{appendix}
\onecolumn

\section{Colour images}
\label{app:colour}

The colour images are made for display only, and we measure nothing on
them. In each filter we subtract the sky, fill small gaps from the
neighbouring pixels, and replace cosmic rays and hot pixels by the local
median; for f23-28-A03 we also replace three small detector artefacts by
hand. The brightness is a noise-weighted sum of the filters. The colour is
measured after smoothing all filters to a common point spread function of
about $0.17''$, with one fixed set of channel gains per filter
combination, and fades to grey in empty sky. The image is shown with an
asinh stretch \citep{lupton2004preparing} and resampled to finer pixels.
The F158 panels of Appendix~\ref{app:cutouts} show the unprocessed data.

\FloatBarrier
\section{F158 and colour images of the candidates}
\label{app:cutouts}

\begin{figure*}[!ht]
\centering
\includegraphics[width=17cm]{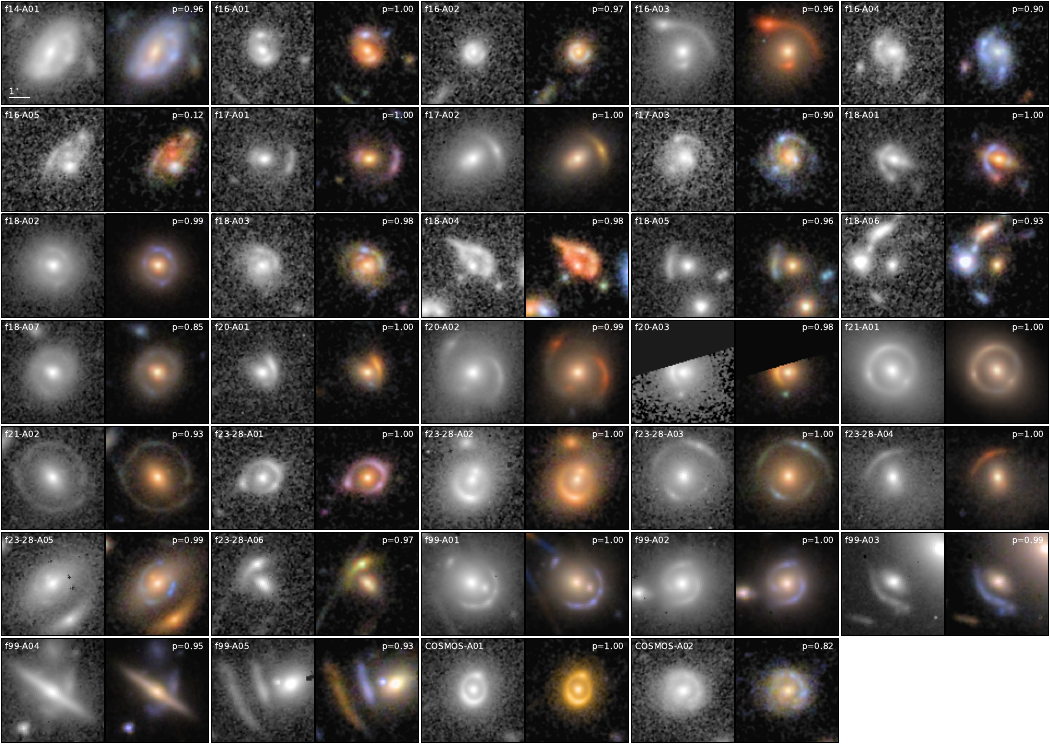}
\caption{Grade A lens candidates. For each candidate the left panel shows
the F158 stack used by the networks (native $0.055''$ pixels) and the
right panel the colour image of Fig.~\ref{fig:gradeA}. Each panel is
$5.2'' \times 5.2''$, with north up and east left. The label gives the
field and candidate name, and $p$ is the ensemble lens score.}
\label{fig:gradeA_pairs}
\end{figure*}
\begin{figure*}[!ht]
\centering
\includegraphics[width=17cm]{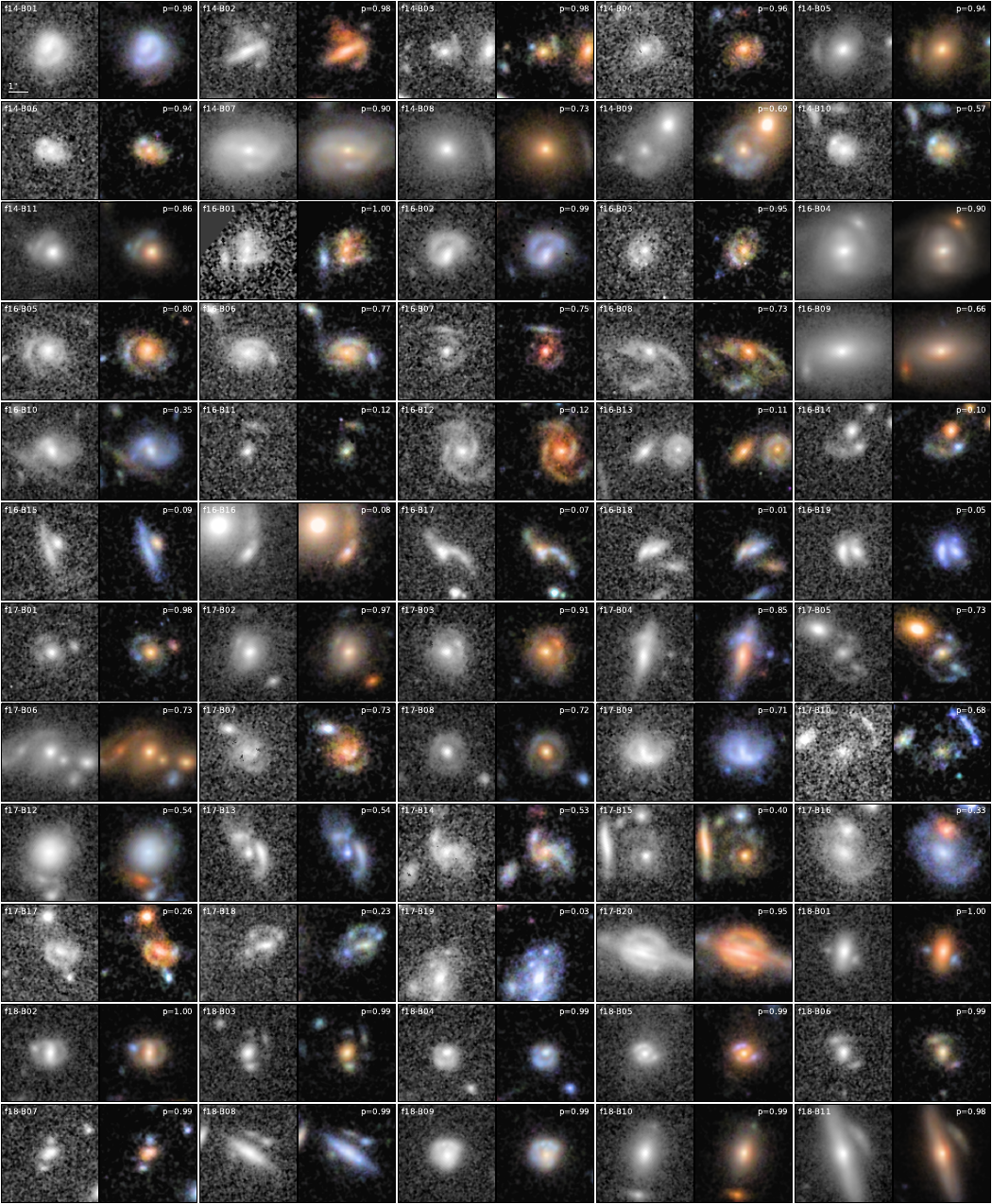}
\caption{Examples of grade B lens candidates, the first page of the full set available at Zenodo \citep{zenodo_cutouts}. For each candidate the left panel shows
the F158 stack used by the networks (native $0.055''$ pixels) and the
right panel the colour image of Fig.~\ref{fig:gradeA}. Each panel is
$5.2'' \times 5.2''$, with north up and east left. The label gives the
field and candidate name, and $p$ is the ensemble lens score.}
\label{fig:gradeB}
\end{figure*}

\begin{figure*}[!ht]
\centering
\includegraphics[width=17cm]{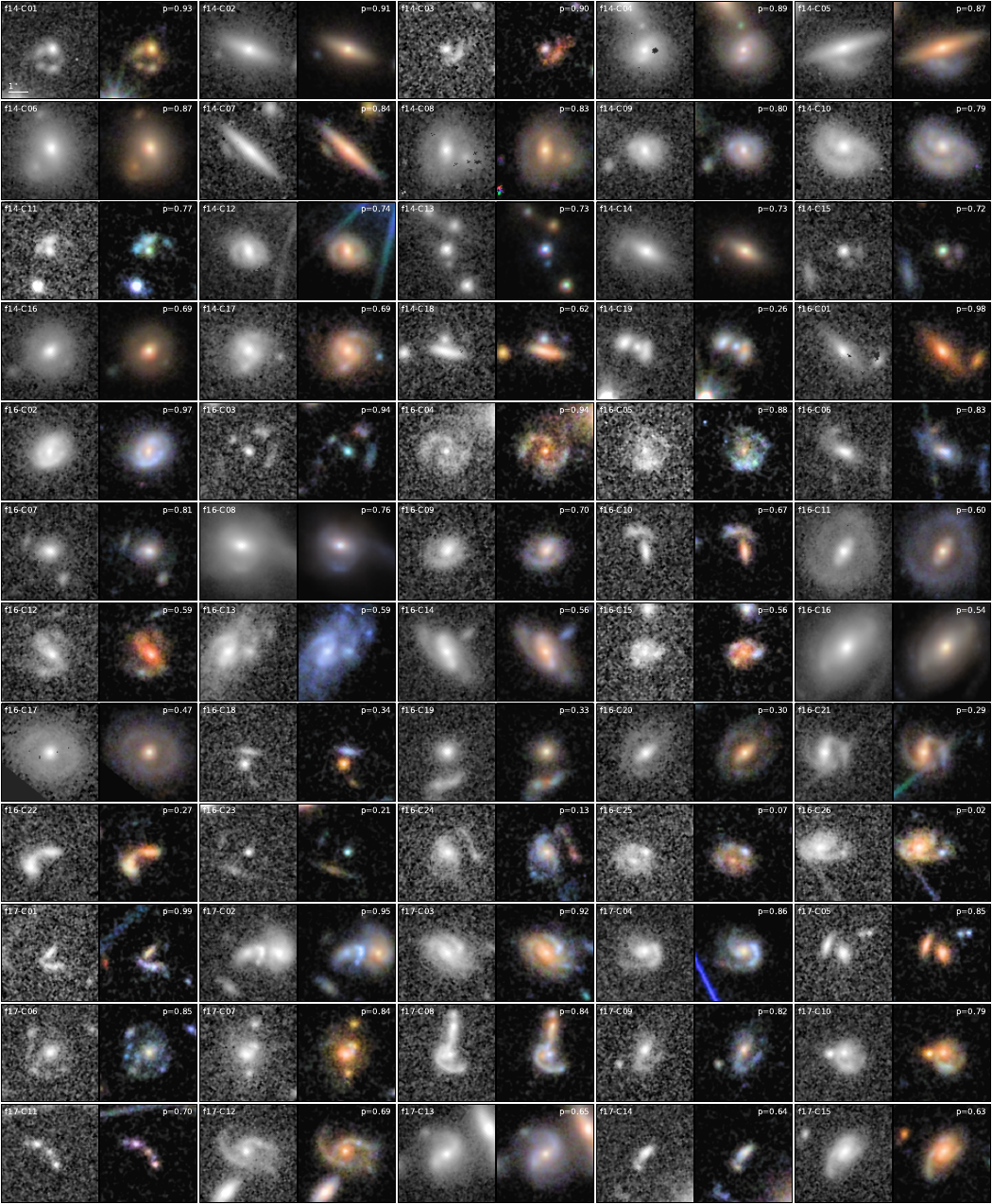}
\caption{Examples of grade C lens candidates, the first page of the full set available at Zenodo \citep{zenodo_cutouts}. For each candidate the left panel shows
the F158 stack used by the networks (native $0.055''$ pixels) and the
right panel the colour image of Fig.~\ref{fig:gradeA}. Each panel is
$5.2'' \times 5.2''$, with north up and east left. The label gives the
field and candidate name, and $p$ is the ensemble lens score.}
\label{fig:gradeC}
\end{figure*}
\begin{figure*}[!ht]
\centering
\includegraphics[width=17cm]{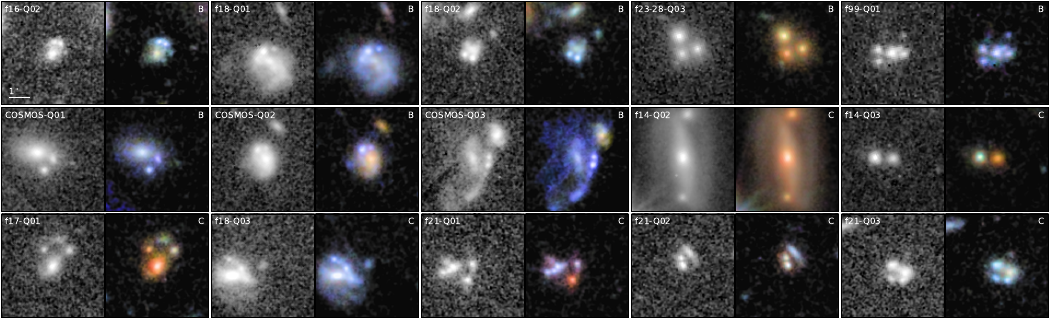}
\caption{Grade B and C lensed-quasar candidates of Table~\ref{tab:qso_sn},
shown as in Fig.~\ref{fig:gradeA_pairs}. The label on the right panel
gives the grade.}
\label{fig:qso_BC}
\end{figure*}

\FloatBarrier
\section{Known COSMOS lenses that we do not recover}
\label{app:missed}

\begin{figure*}[!ht]
\centering
\includegraphics[width=17cm]{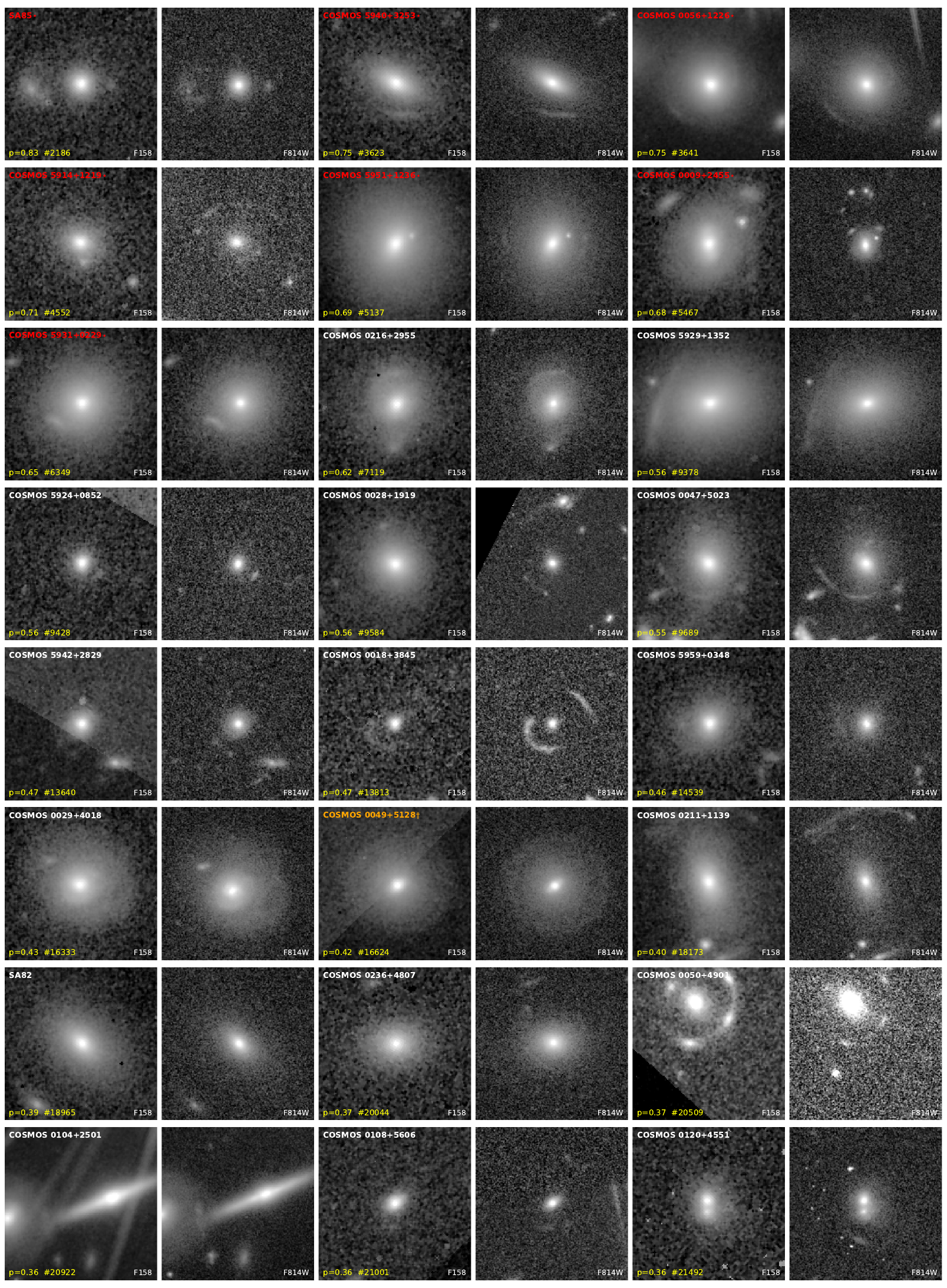}
\caption{Known COSMOS lens systems that are not among our candidates, sorted by rank. Each pair shows the \rst\ F158 stamp (left) and the \textit{HST}/ACS F814W image (right), both $7''\times7''$ with an asinh
stretch. Labels give the name, the score $p$ and the rank. Star (red name):
ranked within the inspected depth but not selected. Dagger (orange name):
a neighbouring source within $3''$ was ranked within the inspected
depth.}
\label{fig:missed1}
\end{figure*}

\begin{figure*}[!ht]
\centering
\includegraphics[width=17cm]{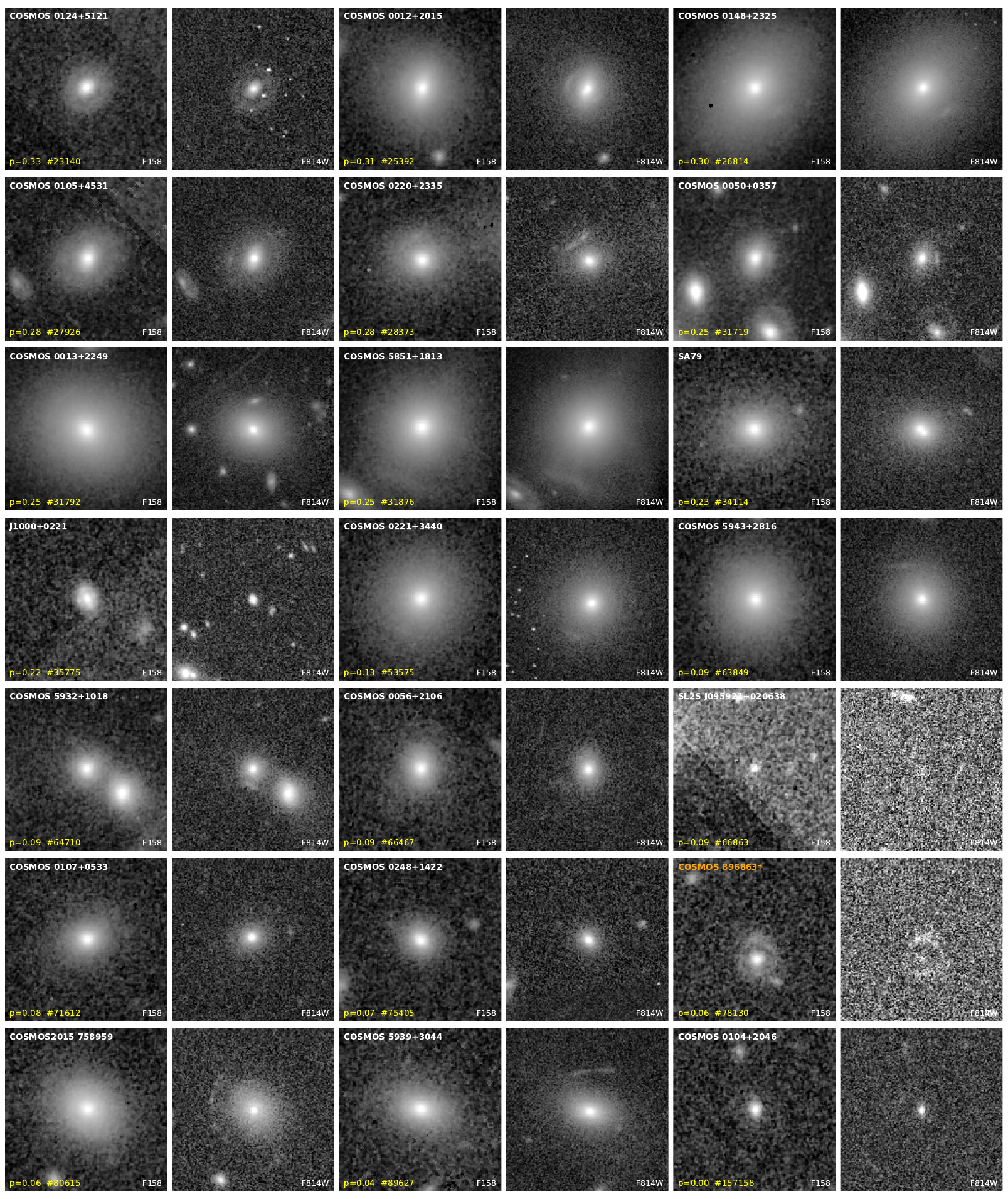}
\caption{Known COSMOS lens systems that are not among our candidates
(continued).}
\label{fig:missed2}
\end{figure*}

Figures~\ref{fig:missed1} and \ref{fig:missed2} show the 45 lens systems
listed in SIMBAD inside our COSMOS footprint that the main search does not recover, including J1000+0221, which was found only in the search for lensed quasars (Sect.~\ref{sec:results:crossmatch}), and Table~\ref{tab:missed} lists them. For each system we show the
\rst\ F158 stamp of the detected source closest to the SIMBAD position,
which is the image our networks scored, and the \textit{HST}/ACS F814W
image at the same position from the Hubble Advanced Products mosaics. The
labels give the ensemble score $p$ and the rank in COSMOS. Systems marked
with a star were ranked within the depth we inspected (rank $\le 6\,764$)
but not selected; for systems marked with a dagger, a neighbouring source
within $3''$ was ranked within this depth. COSMOS 5931+0229 is not covered
by the Hubble Advanced Products mosaics; for it we show the drizzled
F814W image of the single COSMOS visit that covers it (programme 9822),
resampled to the same pixel grid.


\begin{table}[!ht]
\caption{Known COSMOS lens systems that are not among our candidates.}
\label{tab:missed}
\centering
\scriptsize
\setlength{\tabcolsep}{3pt}
\begin{tabular}{lcccccc}
\hline\hline
Name & Ref. & RA & Dec & $p$ & Rank & Sep. \\
 & & (deg) & (deg) & & & ($''$) \\
\hline
SA85$^\star$ & M12 & 150.56167 & $+2.62667$ & 0.827 & 2186 & 0.7 \\
COSMOS 5940+3253$^\star$ & F08 & 149.91833 & $+2.54806$ & 0.755 & 3623 & 1.5 \\
COSMOS 0056+1226$^\star$ & F08 & 150.23625 & $+2.20722$ & 0.754 & 3641 & 1.3 \\
COSMOS 5914+1219$^\star$ & F08,F11 & 149.81125 & $+2.20528$ & 0.713 & 4552 & 0.7 \\
COSMOS 5951+1236$^\star$ & F08 & 149.96250 & $+2.21000$ & 0.690 & 5137 & 1.1 \\
COSMOS 0009+2455$^\star$ & F08 & 150.04042 & $+2.41528$ & 0.678 & 5467 & 1.0 \\
COSMOS 5931+0229$^\star$ & F08 & 149.87958 & $+2.04139$ & 0.649 & 6349 & 0.6 \\
COSMOS 0216+2955 & F08 & 150.57000 & $+2.49861$ & 0.624 & 7119 & 0.8 \\
COSMOS 5929+1352 & F08 & 149.87458 & $+2.23111$ & 0.561 & 9378 & 0.5 \\
COSMOS 5924+0852 & F08 & 149.85292 & $+2.14778$ & 0.560 & 9428 & 0.9 \\
COSMOS 0028+1919 & F08 & 150.11917 & $+2.32194$ & 0.556 & 9584 & 1.3 \\
COSMOS 0047+5023 & F08,F11 & 150.19854 & $+1.83981$ & 0.553 & 9689 & 0.1 \\
COSMOS 5942+2829 & F08 & 149.92792 & $+2.47472$ & 0.472 & 13640 & 1.0 \\
COSMOS 0018+3845 & F08,F11 & 150.07667 & $+2.64583$ & 0.468 & 13813 & 1.4 \\
COSMOS 5959+0348 & F08 & 149.99875 & $+2.06333$ & 0.455 & 14539 & 0.6 \\
COSMOS 0029+4018 & F08 & 150.12333 & $+2.67167$ & 0.426 & 16333 & 0.4 \\
COSMOS 0049+5128$^\dagger$ & F08,F11 & 150.20500 & $+1.85778$ & 0.422 & 16624 & 1.0 \\
COSMOS 0211+1139 & F08 & 150.54667 & $+2.19417$ & 0.399 & 18173 & 0.5 \\
SA82 & M12 & 150.44913 & $+2.36853$ & 0.388 & 18965 & 0.2 \\
COSMOS 0236+4807 & F08 & 150.65000 & $+2.80194$ & 0.373 & 20044 & 0.1 \\
COSMOS 0050+4901 & F08,F11 & 150.21105 & $+2.81718$ & 0.367 & 20509 & 1.9 \\
COSMOS 0104+2501 & F08 & 150.26917 & $+2.41694$ & 0.362 & 20922 & 2.1 \\
COSMOS 0108+5606 & F08 & 150.28333 & $+1.93500$ & 0.361 & 21001 & 1.0 \\
COSMOS 0120+4551 & F08 & 150.33417 & $+1.76417$ & 0.355 & 21492 & 0.9 \\
COSMOS 0124+5121 & F08,F11 & 150.35208 & $+1.85583$ & 0.335 & 23140 & 0.3 \\
COSMOS 0012+2015 & F08 & 150.05263 & $+2.33772$ & 0.309 & 25392 & 0.1 \\
COSMOS 0148+2325 & F08 & 150.45042 & $+2.39028$ & 0.296 & 26814 & 0.5 \\
COSMOS 0105+4531 & F08 & 150.27208 & $+2.75861$ & 0.285 & 27926 & 1.5 \\
COSMOS 0220+2335 & F08 & 150.58417 & $+2.39306$ & 0.281 & 28373 & 1.5 \\
COSMOS 0050+0357 & F08 & 150.21167 & $+2.06583$ & 0.251 & 31719 & 1.2 \\
COSMOS 0013+2249 & F08 & 150.05792 & $+2.38028$ & 0.251 & 31792 & 0.7 \\
COSMOS 5851+1813 & F08 & 149.71625 & $+2.30361$ & 0.250 & 31876 & 1.5 \\
SA79 & M12 & 149.92667 & $+2.49889$ & 0.232 & 34114 & 0.5 \\
J1000+0221 & W13 & 150.07697 & $+2.36076$ & 0.220 & 35775 & 0.1 \\
COSMOS 0221+3440 & F08 & 150.58792 & $+2.57778$ & 0.128 & 53575 & 1.5 \\
COSMOS 5943+2816 & F08 & 149.92958 & $+2.47111$ & 0.094 & 63849 & 1.5 \\
COSMOS 5932+1018 & F08 & 149.88333 & $+2.17167$ & 0.092 & 64710 & 0.8 \\
COSMOS 0056+2106 & F08 & 150.23625 & $+2.35167$ & 0.087 & 66467 & 1.0 \\
SL2S J095921+020638 & other & 149.83750 & $+2.11056$ & 0.086 & 66863 & 6.9 \\
COSMOS 0107+0533 & F08 & 150.28292 & $+2.09250$ & 0.075 & 71612 & 0.8 \\
COSMOS 0248+1422 & F08 & 150.70167 & $+2.23944$ & 0.067 & 75405 & 0.5 \\
COSMOS 896863$^\dagger$ & other & 150.10046 & $+1.89325$ & 0.062 & 78130 & 0.1 \\
COSMOS2015 758959 & other & 150.65605 & $+2.44784$ & 0.058 & 80615 & 0.2 \\
COSMOS 5939+3044 & F08 & 149.91292 & $+2.51222$ & 0.044 & 89627 & 1.0 \\
COSMOS 0104+2046 & F08 & 150.27042 & $+2.34611$ & 0.004 & 157158 & 1.4 \\
\hline
\end{tabular}
\tablefoot{Positions are from SIMBAD. $p$ and rank are those of the
detected source closest to this position, at the separation given in the
last column. A star marks systems ranked within the inspected depth, a
dagger systems with a neighbour within $3''$ ranked within it.
References: F08 \citet{Faure2008}; F11 \citet{Faure2011}; M12
\citet{More2012}; W13 \citet{vanderWel2013}; other: listed as a lens in
SIMBAD only.}
\end{table}

\FloatBarrier
\section{Candidate catalogue}
\label{app:table}

Table~\ref{tab:candidates} lists the 34 grade A lens candidates, ordered by field. The full table of all 728 candidates, grouped by grade and ordered by field in the same way, is available at the CDS. For each candidate it gives the ID, the name from
its coordinates, the field, the position, the ensemble lens score $p$, and
the rank of the candidate within its field. Candidates in f16 and f17,
the fields used for training, are marked with $\dagger$; they have no
rank because the other galaxies of these fields were used to train the
networks. Candidates marked with $\S$ were found in the search for lensed
quasars (Sect.~\ref{sec:disc:qso}), and those marked with $\star$ are
cited in NED in a paper on lens searches (Sect.~\ref{sec:results:crossmatch}).

\begin{longtable}{llcrrrr}
\caption{\label{tab:candidates}Lens candidates of grade A. The full table of all 728 candidates is available at the CDS.}\\
\hline\hline
ID & Name & Field & RA & Dec & $p$ & Rank \\
 & & & (deg) & (deg) & & \\
\hline
\endfirsthead
\caption{continued.}\\
\hline\hline
ID & Name & Field & RA & Dec & $p$ & Rank \\
 & & & (deg) & (deg) & & \\
\hline
\endhead
\hline
\multicolumn{7}{p{0.95\linewidth}}{\footnotesize $p$ is the mean lens
score of the ensemble and Rank the position of the candidate in the
ranking of its field. $^\dagger$~Training field: the candidate was removed
from the training set, and no rank is given because the other galaxies of
the field were used for training. $^\S$~Found in the search for lensed quasars
(Sect.~\ref{sec:disc:qso}) and numbered after the other candidates of its
field and grade; in f16 and f17 these were non-lenses in the training set. $^\star$~Cited in NED in a paper on lens searches. For f23--28 the number in brackets is the
programme 1020 pointing (23 to 28).} \\
\endlastfoot
\hline
\endfoot
\hline
\multicolumn{7}{c}{\it Grade A} \\
\hline
f14-A01 & J151744.53-033921.5 & f14 & 229.43555 & $-3.65596$ & 0.964 & 37 \\
f16-A01 & J102549.63+100713.8 & f16$^\dagger$ & 156.45679 & $+10.12050$ & 0.996 & -- \\
f16-A02 & J102652.92+095536.5 & f16$^\dagger$ & 156.72052 & $+9.92681$ & 0.973 & -- \\
f16-A03 & J102540.92+101209.8 & f16$^\dagger$ & 156.42050 & $+10.20273$ & 0.959 & -- \\
f16-A04 & J102627.32+093836.2 & f16$^\dagger$ & 156.61385 & $+9.64340$ & 0.903 & -- \\
f16-A05 & J102606.47+093741.4 & f16$^\dagger$ & 156.52695 & $+9.62817$ & 0.116 & -- \\
f17-A01 & J102222.15+191508.4 & f17$^\dagger$ & 155.59228 & $+19.25232$ & 0.999 & -- \\
f17-A02 & J102156.81+193051.1 & f17$^\dagger$ & 155.48670 & $+19.51421$ & 0.998 & -- \\
f17-A03 & J102216.48+190937.4 & f17$^\dagger$ & 155.56865 & $+19.16039$ & 0.899 & -- \\
f18-A01 & J092209.19+270635.2 & f18 & 140.53830 & $+27.10976$ & 0.999 & 1 \\
f18-A02 & J092217.77+270018.2 & f18 & 140.57404 & $+27.00505$ & 0.986 & 55 \\
f18-A03 & J092247.87+270727.8 & f18 & 140.69945 & $+27.12440$ & 0.984 & 65 \\
f18-A04 & J092349.75+264150.1 & f18 & 140.95730 & $+26.69724$ & 0.983 & 68 \\
f18-A05 & J092338.74+264015.9 & f18 & 140.91142 & $+26.67107$ & 0.965 & 165 \\
f18-A06 & J092148.67+265614.4 & f18 & 140.45280 & $+26.93733$ & 0.935 & 341 \\
f18-A07 & J092219.28+264337.0 & f18 & 140.58032 & $+26.72696$ & 0.854 & 960 \\
f20-A01 & J201745.20-293546.5 & f20 & 304.43832 & $-29.59624$ & 0.999 & 1 \\
f20-A02 & J201938.66-294344.5 & f20 & 304.91109 & $-29.72904$ & 0.993 & 14 \\
f20-A03 & J201831.94-293541.7 & f20 & 304.63307 & $-29.59492$ & 0.981 & 69 \\
f21-A01 & J222824.16-082933.1 & f21 & 337.10066 & $-8.49251$ & 0.999 & 2 \\
f21-A02 & J222641.88-083218.6 & f21 & 336.67452 & $-8.53850$ & 0.935 & 213 \\
f23-28-A01 & J210613.09-070724.3 & f23-28 (23) & 316.55456 & $-7.12341$ & 1.000 & 1 \\
f23-28-A02 & J211648.77-161338.1 & f23-28 (25) & 319.20319 & $-16.22725$ & 1.000 & 5 \\
f23-28-A03 & J210514.06-072019.0 & f23-28 (23) & 316.30860 & $-7.33862$ & 0.997 & 42 \\
f23-28-A04 & J210554.66-071530.8 & f23-28 (23) & 316.47774 & $-7.25854$ & 0.996 & 55 \\
f23-28-A05 & J213401.54-293507.7 & f23-28 (28) & 323.50644 & $-29.58547$ & 0.991 & 138 \\
f23-28-A06 & J212851.29-245653.4 & f23-28 (27) & 322.21372 & $-24.94817$ & 0.972 & 400 \\
f99-A01 & J201345.72-195951.5 & f99 & 303.44051 & $-19.99763$ & 0.998 & 45 \\
f99-A02 & J201329.94-194257.6 & f99 & 303.37476 & $-19.71599$ & 0.998 & 55 \\
f99-A03 & J201320.34-194605.6 & f99 & 303.33475 & $-19.76822$ & 0.994 & 135 \\
f99-A04 & J201339.66-194728.1 & f99 & 303.41526 & $-19.79113$ & 0.946 & 1736 \\
f99-A05 & J201122.28-194118.9 & f99 & 302.84283 & $-19.68857$ & 0.926 & 2571 \\
COSMOS-A01$^\star$ & J100038.28+024133.9 & COSMOS & 150.15948 & $+2.69274$ & 1.000 & 8 \\
COSMOS-A02$^\star$ & J095930.27+020421.8 & COSMOS & 149.87612 & $+2.07272$ & 0.825 & 2227 \\
\hline
\end{longtable}

\end{appendix}

\end{document}